\documentclass[12pt,draftcls,journal,onecolumn]{IEEEtran}

\usepackage{amssymb,amsthm,amsmath,latexsym}
\usepackage{graphicx}
\usepackage{mathrsfs}
\usepackage{amsfonts}
\usepackage{mathtools}
\usepackage{booktabs,array,enumitem}
\usepackage{color}
\usepackage{url}

\newtheorem{theorem}{Theorem}
\newtheorem{lemma}[theorem]{Lemma}
\newtheorem{remark}[theorem]{Remark}

\newtheorem{definition}[theorem]{Definition}

\newcommand{\F}{\mathbb F}
\newcommand{\C}{\mathcal C}

\newcommand{\Tr}{\operatorname{Tr}}

\DeclareMathOperator{\lcm}{lcm}
\begin{document}
\title{Covering Radius of Several Families of Ternary Cyclic Codes with two or three zeros}
\author{Han Yu} 
\maketitle
\begin{abstract}
	We determine the covering radii of four families of ternary cyclic
	codes of length $3^m-1$ using representations of syndromes by
	parity-check columns. For even $m$, finite-field power sums and
	explicit norm calculations give covering radius $3$ for the
	three-zero families with defining exponents
	$\{0,1,2\cdot 3^{m-1}-3^{m/2-1}-1\}$ and
	$\{0,1,(3^m-1)/2+3^{m/2}+1\}$, with the second family having
	covering radius $2$ when $m=2$.
	The two-zero family with defining exponents $\{2,3^{m/2}+2\}$
	has covering radius $3$ for every positive even $m$.
	For $m\geq 8$, the upper bound follows from elementary syndrome
	constructions and the Hasse--Weil bound on a smooth plane quartic.
	The cases $m=2,4,6$ are verified by exhaustive enumeration using
	exact finite-field arithmetic.
	For odd $m$, the family with specified zeros
	$\alpha,-\alpha,\alpha^t$ has covering radius $4$ under the
	prescribed congruence conditions on $t$ when $\gcd(m,k)<m$,
	and covering radius $2$ when $m\mid k$. In the nondegenerate
	case, quadratic-form ranks and additive character sums yield
	the upper bound, while explicit syndromes give the matching
	lower bound.
\end{abstract}


\IEEEpeerreviewmaketitle

\section{Introduction}

The covering radius of a code is the maximum Hamming distance from
a vector in the ambient space to the code. For a linear code, it
equals the maximum weight of its coset leaders and can be
characterized through representations of syndromes by parity-check
columns. The covering radius is an important parameter in coding
theory and has applications in decoding, covering problems in
Hamming spaces, and quantization; see the survey of Cohen,
Karpovsky, Mattson, and Schatz \cite{survey} and the monograph of
Cohen, Honkala, Litsyn, and Lobstein \cite{covering}.

Determining the covering radii of cyclic codes remains an
interesting problem in coding theory. Finite-field methods provide
effective tools for investigating this problem by reducing syndrome
representations to the solvability of systems of equations over
finite fields. Franken and Cohen \cite{franken} determined the
covering radii of certain primitive ternary BCH codes with designed
distances $8$ and $14$ for sufficiently large extension degrees,
using Galois-theoretic criteria for polynomial splitting.
Furthermore, quadratic forms and exponential sums have been widely
used to investigate the weight distributions of cyclic codes.
In particular, Zheng, Wang, Yu, and Liu \cite{zheng} studied several
classes of $p$-ary cyclic codes associated with four congruence
conditions on an exponent $t$. Their results on the ranks of
quadratic forms provide an important tool for determining the
covering radii of the corresponding dual codes.
Background on cyclic codes, finite fields, and algebraic function
fields can be found in \cite{huffman,lidl,stichtenoth}.

In this paper, we investigate the covering radii of four families
of ternary cyclic codes of length $3^m-1$ defined by two or three
specified zeros. Our approach is based on the characterization of
the covering radius in terms of representations of syndromes by
parity-check columns, together with finite-field power sums,
algebraic curves, and additive character sums.

Building on the optimal ternary cyclic codes with two or three zeros
constructed by Wu et al.~\cite{wu2025}, we determine the covering radii of
three representative families:
\[
\mathcal{C}_{(0,1,e_1)},\qquad
\mathcal{C}_{(0,1,e_2)},\qquad
\mathcal{C}_{(2,\,3^{m/2}+2)}.
\]
First, for positive even $m$, we consider two families of ternary
cyclic codes with defining exponents $\{0,1,e_i\}$, where
\[
e_1=2\cdot 3^{m-1}-3^{m/2-1}-1,
\qquad
e_2=\frac{3^m-1}{2}+3^{m/2}+1.
\]
By exploiting the special algebraic structures of the defining
exponents, we establish the solvability of the corresponding
syndrome equations using finite-field power sums and explicit
norm calculations. Consequently, the covering radius of the first
family is $3$ for every positive even $m$, while that of the second
family is $3$ for even $m\geq 4$ and $2$ for $m=2$.

Next, we investigate the ternary cyclic codes with defining
exponents $\{2,3^{m/2}+2\}$ for positive even $m$.
Elementary constructions establish three-column representations
for syndromes whose first component is a square or whose second
component is zero. For the remaining syndromes, the solvability
problem is reduced to the existence of rational points on a smooth
geometrically irreducible plane quartic of genus $3$.
Applying the Hasse--Weil bound yields the desired upper bound for
even $m\geq 8$. The remaining cases $m=2,4,6$ are verified by
exhaustive enumeration using exact finite-field arithmetic.
Together with an explicit syndrome that cannot be represented
by at most two parity-check columns, these results establish
that the covering radius is $3$ for every positive even $m$.

Finally, for odd $m\geq 3$, we consider a family of ternary cyclic
codes with specified zeros $\alpha$, $-\alpha$, and $\alpha^t$,
where $t$ satisfies one of the four congruence conditions
considered in \cite{zheng}. By employing known results on the
ranks of quadratic forms and evaluating the associated additive
character sums, we establish the solvability of a system of
equations involving nonzero squares. This yields a four-column
upper bound for the covering radius. A matching lower bound
is obtained by identifying explicit syndromes that cannot be
represented by at most three parity-check columns. Consequently,
the covering radius is $4$ when $\gcd(m,k)<m$ and $2$ when
$m\mid k$, in which case the third specified zero coincides
with one of the first two.

The remainder of this paper is organized as follows.
Section~\ref{sec:prelim} introduces the notation and preliminary
results.
Section~\ref{sec:norm} determines the covering radii of the two
families defined by three zeros for even $m$.
Section~\ref{sec:quartic} establishes the covering radius of the
two-zero family using algebraic curves.
Section~\ref{sec:odd} determines the covering radius of the
three-zero family for odd $m$ by means of quadratic forms and
additive character sums.
Finally, Appendix~\ref{app:computation} presents the
reproducible finite-field verification for the small parameter
cases.

\section{Preliminaries}\label{sec:prelim}
\subsection{Cyclic codes defined by zeros}
Let $n$ be a positive integer relatively prime to $3$, and let $E$ be an extension of $\F_3$ containing a primitive $n$th root of unity $\alpha$. Associate a vector $c=(c_0,\ldots,c_{n-1})\in\F_3^n$ with the residue class of
\[
c(x)=\sum_{j=0}^{n-1}c_jx^j
\quad\text{in }\F_3[x]/(x^n-1).
\]
A linear code is cyclic if it is invariant under the shift $(c_0,\ldots,c_{n-1})\mapsto(c_{n-1},c_0,\ldots,c_{n-2})$. Under the polynomial correspondence, this is equivalent to being an ideal. Every cyclic code is generated by a unique monic divisor $g(X)$ of $X^n-1$ \cite[Chapter~4]{huffman}.

\begin{definition}
For a set of exponents $T\subseteq\mathbb Z/n\mathbb Z$, define
\begin{equation}\label{eq:zero-code}
\C(T)=\left\{c\in\F_3^n:\sum_{j=0}^{n-1}c_j\alpha^{ej}=0\text{ for every }e\in T\right\}.
\end{equation}
We write $\C_{(e_1,\ldots,e_r)}$ for $\C(\{e_1,\ldots,e_r\})$. Thus the specified elements $\alpha^{e_i}$ are zeros of every codeword polynomial, and equivalently of the generator polynomial.
\end{definition}

Since the coefficients are in $\F_3$, the equality $c(\alpha^e)=0$ implies $c(\alpha^{3e})=c(\alpha^e)^3=0$. The complete defining set therefore contains the ternary cyclotomic cosets
$
C_e=\{3^je\bmod n:j\ge0\}.
$
If $M_e(X)$ is the minimal polynomial of $\alpha^e$ over $\F_3$, then
\begin{equation}\label{eq:generator}
g(X)=\lcm_{e\in T}M_e(X),\qquad \dim_{\F_3}\C(T)=n-\deg g.
\end{equation}
The least common multiple is necessary when specified exponents belong to the same cyclotomic coset. In particular, exponent $0$ specifies the zero $1$ and contributes the equation $\sum_jc_j=0$. 

\subsection{Extension-field notation for parity-check matrices}
For $T=\{e_1,\ldots,e_r\}$, a compact form of the parity-check equations is
\begin{equation}\label{eq:compactH}
H_E=\begin{pmatrix}
1&\alpha^{e_1}&\cdots&\alpha^{(n-1)e_1}\\
\vdots&\vdots&&\vdots\\
1&\alpha^{e_r}&\cdots&\alpha^{(n-1)e_r}
\end{pmatrix}.
\end{equation}
This is a matrix over $E$, and is not generally an $r$-row parity-check matrix over $\F_3$. To obtain a genuine ternary matrix, fix an $\F_3$-basis $\mathcal B$ of $E$ and replace each entry $z$ by its coordinate column $[z]_{\mathcal B}$. Each extension-field row becomes $[E:\F_3]$ ternary rows. When a row takes values in a smaller subfield, a basis of that subfield suffices. The expanded matrix has exactly the kernel in \eqref{eq:zero-code}; some rows may be redundant.

In the primitive case $n=3^m-1$, we often put $F=\F_{3^m}$ and label coordinates by $x=\alpha^j\in F^*$. The column associated with $x$ is then written
\[
h(x)=(x^{e_1},\ldots,x^{e_r})^{\mathsf T}.
\]
All linear combinations of columns in this paper have coefficients in $\F_3$, even when the columns are written using extension-field entries.

\subsection{Covering radius, syndromes, and coset leaders}
Let $C$ be an $[n,k]$ linear code over $\mathbb F_q$, and let
$H\in\mathbb F_q^{(n-k)\times n}$ be a parity-check matrix of $C$.

\begin{definition}[Covering radius]
	The covering radius of $C$ is defined by
	\[
	\rho(C)=\max_{x\in\mathbb F_q^n}d(x,C),
	\qquad
	d(x,C)=\min_{c\in C}d(x,c),
	\]
	where $d(x,c)$ denotes the Hamming distance.
\end{definition}

\begin{definition}[Syndrome and coset leader]
	The syndrome of a vector $x\in\mathbb F_q^n$ is defined by
	\[
	S(x)=Hx^{\mathsf T}.
	\]
	Two vectors belong to the same coset of $C$ if and only if they
	have the same syndrome. Thus, the cosets of $C$ are in one-to-one
	correspondence with the syndromes in $\mathbb F_q^{n-k}$.
	
	A vector of minimum Hamming weight in a coset is called a
	\emph{coset leader}. For a syndrome $s\in\mathbb F_q^{n-k}$,
	the corresponding coset leader weight is denoted by
	\[
	\mu (s)=\min\{\operatorname{wt}(e):
	e\in\mathbb F_q^n,\ He^{\mathsf T}=s\}.
	\]
\end{definition}

\begin{lemma}[Syndrome characterization of the covering radius,
	{\cite[Theorem~1]{bouyukliev2026covering}}]
	We have
	\[
	\rho(C)=\max_{s\in\mathbb F_q^{n-k}}\mu(s).
	\]
	Equivalently, $\rho(C)$ is the smallest nonnegative integer $r$
	such that every syndrome can be expressed as a linear combination
	of at most $r$ columns of $H$.
\end{lemma}

\begin{remark}	
	Thus, to prove that $\rho(C)=r$ for $r\ge1$, it suffices to show that:
	\begin{enumerate}
		\item Every $S\in V$ can be expressed as an
		$\mathbb F_q$-linear combination of at most $r$ parity-check columns.
		\item There exists an $S\in V$ that cannot be
		expressed as an $\mathbb F_q$-linear combination of at most $r-1$
		parity-check columns.
	\end{enumerate}
	
	An invertible $\mathbb F_q$-linear transformation of the syndrome
	coordinates preserves the corresponding coset leader weights.
	Permuting the code coordinates or multiplying each coordinate by
	a nonzero field element also preserves Hamming weight and covering
	radius. If the column map $h$ extends to zero with $h(0)=0$, we may
	use $h(0)$ in a construction to represent an omitted term.
\end{remark}

\subsection{Finite-field facts}

\begin{definition}[Quadratic character {\cite{lidl}}]
	\label{def:quadratic-character}
	Let $K=\mathbb F_q$, where $q$ is odd.
	The quadratic character of $K$, extended to zero,
	is the map $\chi:K\to\{0,1,-1\}$ defined by
	\[
	\chi(u)=u^{(q-1)/2}=
	\begin{cases}
		0,  & u=0,\\
		1,  & u \text{ is a nonzero square in } K,\\
		-1,  & u \text{ is a nonsquare in } K.
	\end{cases}
	\]
	Thus, for $u\in K^*$, we have $\chi(u)=1$
	if and only if $u=v^2$ for some $v\in K^*$.
\end{definition}

\subsection{Genus and rational points of algebraic curves}

\begin{lemma}[Genus formula for a plane curve
    {\cite[Sec.~2]{anni2023smooth}}]
	\label{lem:plane-curve-genus-bound}
	Let $\mathcal C\subseteq\mathbb P^2$ be a smooth
	projective plane curve of degree $D\ge1$
	defined over $\mathbb F_q$. Then its genus is
	\[
	g(\mathcal C)
	=\frac{(D-1)(D-2)}{2}.
	\]
	\end{lemma}
	
\begin{lemma}[Hasse--Weil bound
	{\cite[p.~6]{schoof1992curves}}]
	\label{lem:hasse-weil-bound}
	Let $\mathcal X$ be a smooth projective geometrically
	irreducible curve over $\mathbb F_q$ of genus $g$, and put $N_q=\#\mathcal C(\mathbb F_q)$. Then
	\[
	\left|N_q-(q+1)\right|
	\le
	2g\sqrt q.
	\]
	In particular,
	\[
	N_q\ge q+1-2g\sqrt q.
	\]
\end{lemma}

The Hasse--Weil bound can equivalently be stated in terms
of the number of rational places of the function field
$\mathbb F_q(\mathcal X)$; see also
\cite[Theorem~5.2.3]{stichtenoth}.

\section{Two families defined by three zeros, Including the Zero Exponent}\label{sec:norm}
\subsection{Definitions and the main result}
Throughout this section let
$m$ is positive even, $n=3^m-1$ and let $\alpha$ generate $\F_{3^m}^*$. Define
$e_1=2\cdot3^{m-1}-3^{\frac{m}{2}-1}-1$ and $e_2=\frac{3^m-1}{2}+3^\frac{m}{2}+1$,
and, using the zero convention of Section~\ref{sec:prelim}, put
\begin{equation}\label{eq:norm-codes}
\C_i=\C_{(0,1,e_i)}=\left\{c\in\F_3^n:\sum_{j=0}^{n-1}c_j=\sum_{j=0}^{n-1}c_j \alpha^j=\sum_{j=0}^{n-1}c_j\alpha^{je_i}=0\right\},\quad i=1,2.
\end{equation}
In particular, the zero $1$ is present in both definitions.
The congruence
$
3e_1\equiv-(3^{\frac{m}{2}}+1)\pmod{3^m-1}
$ and $e_2\equiv2\pmod{3^{\frac{m}{2}}-1}$. Its parity-check matrix, written in extension-field notation, is
\[
H_i=
\begin{pmatrix}
	1 & 1 & 1 & \cdots & 1\\
	1 & \alpha & \alpha^2 & \cdots & \alpha^{n-1}\\
	1 & \alpha^{e_i} & \alpha^{2e_i} & \cdots & \alpha^{(n-1)e_i}
\end{pmatrix}.
\]
For every $x\in\F_{3^m}$, we have
$x^{e_i}\in\F_{3^{m/2}}$, $i=1,2$.

\begin{theorem}\label{thm:norm-radius}
The codes in \eqref{eq:norm-codes} satisfy
\[
\rho(\C_1)=3\quad(m\ge2),\qquad
\rho(\C_2)=\begin{cases}2,&m=2,\\3,&m\ge4.\end{cases}
\]
Moreover, $\dim\C_1=3^m-\frac{3m}{2}-2$ for $m\ge2$ and $\dim\C_2=3^m-\frac{3m}{2}-2$ for $m\ge4$. When $m=2$, $\dim\C_2=5$.
\end{theorem}

\begin{lemma}\label{lem:norm-difference}
For $C_1$ and $m \ge2$ is even, the following assertion holds: for every $b\in \F_{3^m}^*$ and $c\in \F_{3^ \frac{m}{2}}$, there exist $x,y\in  \F_{3^m}^*$ with
\begin{equation}\label{eq:norm-difference}
\begin{cases}
	k_1+k_2=0,\\
	k_1x+k_2y=b,\\
	k_1x^{e_1}+k_2y^{e_1}=c.
\end{cases}
\end{equation}
\end{lemma}
\begin{proof}
	
The first equation gives \(k_1=-k_2\). Without loss of generality, assume that \((k_1,k_2)=(1,-1)\). Then the second equation gives
$y=x-b$, so we need to find $x\in\mathbb{F}_{3^m}\setminus\{0,b\}$ such that $x^{e_1}-(x-b)^{e_1}=c$. Also because $3e_1 \equiv -(3^{\frac{m}{2}}+1) \pmod{3^m-1}$, hence,
\[
\begin{aligned}
	x^{e_1}-(x-b)^{e_1}=c
	&\iff
	\frac{1}{x^{3^{m/2}+1}}
	-
	\frac{1}{(x-b)^{3^{m/2}+1}}
	=c^3\\
	&\iff
	c^3\bigl(x(x-b)\bigr)^{3^{m/2}+1}
	+x^{3^{m/2}+1}
	-(x-b)^{3^{m/2}+1}
	=0.
\end{aligned}
\]
\begin{itemize}
	\item If \(c=0\), then taking \(x=-b\) and \(y=b\) satisfies
	the system \eqref{eq:norm-difference}.
	
	\item If \(c\ne 0\), define
	$
	P(x)=c^3\bigl(x(x-b)\bigr)^{3^{m/2}+1}
	+x^{3^{m/2}+1}
	-(x-b)^{3^{m/2}+1}.
	$
	Let \(N\) denote the number of roots of \(P(x)\) in
	\(\mathbb{F}_{3^m}\).
\end{itemize}	
Since \(P(x)\in\mathbb{F}_{3^{m/2}}\) for every
\(x\in\mathbb{F}_{3^m}\), we have
\[
P(x)^{3^{m/2}-1}
=
\begin{cases}
	0, & \text{if } P(x)=0,\\
	1, & \text{if } P(x)\ne 0.
\end{cases}\]
Hence
\[
N
=\sum_{x\in\mathbb{F}_{3^m}}
\left(1-P(x)^{3^{m/2}-1}\right)
\equiv
-\sum_{x\in\mathbb{F}_{3^m}}
P(x)^{3^{m/2}-1}
\pmod{3}.
\]
$deg P(x)^{3^{\frac{m}{2}}-1}=2(3^m-1)$, for every positive integer \(j\),
\[
\sum_{x\in\mathbb{F}_{3^m}}x^j
=
\begin{cases}
	-1, & \text{if } (3^m-1)\mid j,\\
	0, & \text{otherwise}.
\end{cases}
\]
Therefore, only the terms of degrees \(2(3^m-1)\) and \(3^m-1\)
in \(P(x)^{3^{m/2}-1}\) contribute to the sum.\\
The coefficient of \(x^{2(3^m-1)}\) is
$
c^{3(3^{m/2}-1)}=1.
$
By binomial theorem,
\[
\begin{aligned}
	P(x)^{3^{m/2}-1}
	={}&
	\sum_{j=0}^{3^{m/2}-1}
	\sum_{k=0}^{j}
	\sum_{i=0}^{(3^{m/2}+1)j}
	\binom{3^{m/2}-1}{j}
	\binom{j}{k}
	\binom{(3^{m/2}+1)j}{i} \\
	&\qquad\qquad\cdot
	(-1)^{j-k}c^{3k}(-b)^i
	x^{(3^{m/2}+1)(3^{m/2}-1+k)-i}.
\end{aligned}
\]

The coefficient of \(x^{3^m-1}\) is
\[
\begin{aligned}
	&\sum_{j=0}^{3^{m/2}-1}
	\binom{3^{m/2}-1}{j}
	\sum_{k=0}^{j}
	\binom{j}{k}
	\binom{(3^{m/2}+1)j}{(3^{m/2}+1)k}
	(-1)^{j-k}
	\bigl(c^3b^{3^{m/2}+1}\bigr)^k\\
	&\equiv
	\sum_{j=0}^{3^{m/2}-1}
	\binom{3^{m/2}-1}{j}
	\sum_{k=0}^{j}
	\binom{j}{k}
	(-1)^{j-k}
	\bigl(c^3b^{3^{m/2}+1}\bigr)^k\\
	&=
	\sum_{j=0}^{3^{m/2}-1}
	\binom{3^{m/2}-1}{j}
	\bigl(c^3b^{3^{m/2}+1}-1\bigr)^j\\
	&=
	\bigl(c^3b^{3^{m/2}+1}-1+1\bigr)^{3^{m/2}-1}\\
	&=
	\bigl(c^3b^{3^{m/2}+1}\bigr)^{3^{m/2}-1}
	\equiv1\pmod{3}.
\end{aligned}
\]
The Lucas's theorem is used above, so
\[
\binom{(3^{\frac{m}{2}}+1)j}{(3^{\frac{m}{2}}+1)k} \equiv {\binom{j}{k}}^2 \pmod{3}
\]
Therefore,
\[
N\equiv
-\sum_{x\in\mathbb{F}_{3^m}}
\left(x^{2(3^m-1)}+x^{3^m-1}\right)
\equiv 2\pmod{3}.
\]
Also because $P(0) \ne0$, $P(b)\ne0$, this shows that there exists $x\in\mathbb{F}_{3^m}\setminus\{0,b\}$ such that
\(P(x)=0\). Hence, the system  \eqref{eq:norm-difference} has a solution in
\(\mathbb{F}_{3^m}^{*}\).
\end{proof}

\begin{lemma}\label{lem:C1 up bound}
	For $C_1$ and $m \ge2$ is even, $ \rho(C_1)\leq 3$.
\end{lemma}
\begin{proof}
We prove that every $(a,b,c)\in\F_3\oplus \F_{3^m}\oplus \F_{3^\frac{m}{2}}$ can be represented as a $\mathbb{F}_3$-linear
combination of three columns\\
If $a=0$ and $b \ne0$, Lemma~\ref{lem:norm-difference} gives exist \(x,y\in\mathbb{F}_{3^m}^{*}\) such that:
\[
\begin{pmatrix}
	0\\
	b\\
	c
\end{pmatrix}
=
\begin{pmatrix}
	1\\
	x\\
	x^{e_1}
\end{pmatrix}
-
\begin{pmatrix}
	1\\
	y\\
	y^{e_1}
\end{pmatrix}.
\]
If $a\ne0$, choose $x\in \F_{3^m}^*$ with $b-ax\ne0$.
\[
\begin{pmatrix}
	a\\
	b\\
	c
\end{pmatrix}
-
a
\begin{pmatrix}
	1\\
	x\\
	x^{e_1}
\end{pmatrix}
=
\begin{pmatrix}
	0\\
	b-ax\\
	c-ax^{e_1}
\end{pmatrix}
=
\begin{pmatrix}
	1\\
	y\\
	y^{e_1}
\end{pmatrix}
-
\begin{pmatrix}
	1\\
	z\\
	z^{e_1}
\end{pmatrix}.
\]
It remains to represent $(0,0,c)$, where we may assume $c\ne0$. The syndrome \((0,0,c)\) can be represented as a linear combination
of three columns if and only if there exist
\(k_1,k_2,k_3\in\mathbb{F}_3^{*}\) and
\(x,y,z\in\mathbb{F}_{3^m}^{*}\) such that
\begin{equation}\label{eq:system}
\begin{cases}
	k_1+k_2+k_3=0,\\
	k_1x+k_2y+k_3z=0,\\
	k_1x^{e_1}+k_2y^{e_1}+k_3z^{e_1}=c.
\end{cases}
\end{equation}
Take \(k_1=k_2=k_3=1\), and choose
\(z\) such that
$
z^{3^{m/2}+1}=c^{-3}.
$
Choose \(i\in\mathbb{F}_{3^m}^{*}\) such that
\(i^{3^{m/2}+1}=-1\), and let
$x=\frac{(i-1)z}{2}$ and $y=\frac{(-1-i)z}{2}$.  Consequently,
\[
x+y+z=\frac{(i-1)z}{2}+\frac{(-1-i)z}{2}+z=0.
\]
Moreover,
\[
\begin{aligned}
	&\frac{1}{x^{3^{m/2}+1}}
	+\frac{1}{y^{3^{m/2}+1}}
	+\frac{1}{z^{3^{m/2}+1}}\\
	&=\frac{x^{3^{m/2}+1}+y^{3^{m/2}+1}}
	{x^{3^{m/2}+1}y^{3^{m/2}+1}}+c^3\\
	&=\frac{\frac{1}{2}\left[
		(x+y)^{3^{m/2}+1}+(x-y)^{3^{m/2}+1}
		\right]}
	{x^{3^{m/2}+1}y^{3^{m/2}+1}}+c^3\\
	&=\frac{\frac{1}{2}\left[
		(-z)^{3^{m/2}+1}+(iz)^{3^{m/2}+1}
		\right]}
	{x^{3^{m/2}+1}y^{3^{m/2}+1}}+c^3\\
	&=c^3.
\end{aligned}
\]
Hence,
\[
x^{e_1}+y^{e_1}+z^{e_1}=c.
\]
Then the system \eqref{eq:system} is solvable.
\end{proof}

\begin{lemma}\label{lem:C2 two columns}
For $C_2$ and $m \ge4$ is even, the following assertion holds: for every $b\in \F_{3^m}^*$ and $c\in \F_{3^ \frac{m}{2}}$, there exist $x,y\in  \F_{3^m}^*$ with
\begin{equation}\label{eq:C2 two columns}
	\begin{cases}
		k_1+k_2=0,\\
		k_1x+k_2y=b,\\
		k_1x^{e_2}+k_2y^{e_2}=c.
	\end{cases}
\end{equation}
\end{lemma}
\begin{proof}
The first equation gives \(k_1=-k_2\). Without loss of generality, assume that \((k_1,k_2)=(1,-1)\). Then the second equation gives
$y=x-b$. Hence,
\[
x^{e_2}-y^{e_2}=c
\iff
x^{e_2}-(x-b)^{e_2}=c.
\]
If \(c\ne\pm b^{e_2}\), take
$x=\frac{c+b^{e_2}}{2b^{e_2-1}}$, then
$x-b=\frac{c-b^{e_2}}{2b^{e_2-1}}$.
Since
$
b^{e_2}
=
\left(b^{3^{\frac{m}{2}}+1}\right)^{(3^{\frac{m}{2}}+1)/2}
\in\mathbb{F}_{3^{\frac{m}{2}}},
$
we obtain
\[
\frac{x}{b}
=
\frac{c+b^{e_2}}{2b^{e_2}}
\in\mathbb{F}_{3^{m/2}},
\qquad
\frac{x-b}{b}\in\mathbb{F}_{3^{m/2}}.
\]
Therefore,
\[
\begin{aligned}
	x^{e_2}-(x-b)^{e_2}
	&=
	b^{e_2}
	\left[
	\left(\frac{x}{b}\right)^2
	-
	\left(\frac{x-b}{b}\right)^2
	\right]\\
	&=2b^{e_2-1}x-b^{e_2}\\
	&=c.
\end{aligned}
\]
If \(c=\pm b^{e_2}\), choose
\(u\in\mathbb{F}_{3^m}^{*}\) such that
$
u^{3^{m/2}}=-u
$ and $u^2 \ne -1.$
Consider
$
\frac{b(u^2+1)}{u}$ and
$
\frac{b(u^2+1)}{u}-b=\frac{b(u+1)^2}{u}.
$
Since \(u^2+1\in\mathbb{F}_{3^{m/2}}\), we have
$
(u^2+1)^{e_2}=(u^2+1)^2.
$
Moreover,
$
2e_2\equiv 2(3^{m/2}+1)\pmod{3^m-1}.
$
Thus,
\[
\begin{aligned}
	(u+1)^{2e_2}
	&=\left((u+1)^{3^{m/2}+1}\right)^2\\
	&=\bigl((1-u)(1+u)\bigr)^2\\
	&=(1-u^2)^2.
\end{aligned}
\]
Consequently,
\[
\begin{aligned}
	(\frac{b(u^2+1)}{u})^{e_2}-(\frac{b(u+1)^2}{u})^{e_2}
	&=
	\frac{b^{e_2}}{u^{e_2}}
	\left[
	(u^2+1)^{e_2}-(u+1)^{2e_2}
	\right]\\
	&=
	\frac{b^{e_2}}{u^{e_2}}
	\left[
	(u^2+1)^2-(1-u^2)^2
	\right]\\
	&=b^{e_2}\frac{u^2}{u^{e_2}}.
\end{aligned}
\]

\[
u^{e_2}=u^2u^{(3^{m/2}-1)\left(\frac{3^{m/2}+3}{2}\right)}=(-1)^{\frac{3^{m/2}+3}{2}}u^2=\begin{cases}
	u^2, & \text{if } m\equiv 0\pmod{4},\\
	-u^2, & \text{if } m\equiv 2\pmod{4}.
\end{cases}
\]
When $m\equiv 0\pmod{4}$, if $c=b^{e_2}$ taking
$
x=\frac{b(u^2+1)}{u}
$
gives
$
x^{e_2}-(x-b)^{e_2}=b^{e_2},
$
if $c=-b^{e_2}$ taking
$
x=-\frac{b(u+1)^2}{u}
$
gives
$
x^{e_2}-(x-b)^{e_2}=-b^{e_2}.
$\\
When $m\equiv 2\pmod{4}$, if $c=b^{e_2}$ taking
$
x=-\frac{b(u+1)^2}{u}
$
gives
$
x^{e_2}-(x-b)^{e_2}=b^{e_2},
$
if $c=-b^{e_2}$ taking
$
x=\frac{b(u^2+1)}{u}
$
gives
$
x^{e_2}-(x-b)^{e_2}=-b^{e_2}.
$
\end{proof}	

\begin{lemma}\label{lem:C2 up bound}
	For $C_2$ and $m \ge4$ is even, $ \rho(C_2)\leq 3$.
\end{lemma}
\begin{proof}
We prove that every $(a,b,c)\in\F_3\oplus \F_{3^m}\oplus \F_{3^\frac{m}{2}}$ can be represented as a $\mathbb{F}_3$-linear
combination of three columns.\\
If $a=0$ and $b \ne0$, Lemma~\ref{lem:C2 two columns} gives exist \(x,y\in\mathbb{F}_{3^m}^{*}\) such that:
\[
\begin{pmatrix}
	0\\
	b\\
	c
\end{pmatrix}
=
\begin{pmatrix}
	1\\
	x\\
	x^{e_2}
\end{pmatrix}
-
\begin{pmatrix}
	1\\
	y\\
	y^{e_2}
\end{pmatrix}.
\]
If $a\ne0$, choose $x\in\mathbb{F}_{3^m}^{*}$ with $b-ax\ne0$.
\[
\begin{pmatrix}
	a\\
	b\\
	c
\end{pmatrix}
-
a
\begin{pmatrix}
	1\\
	x\\
	x^{e_2}
\end{pmatrix}
=
\begin{pmatrix}
	0\\
	b-ax\\
	c-ax^{e_2}
\end{pmatrix}
=
\begin{pmatrix}
	1\\
	y\\
	y^{e_2}
\end{pmatrix}
-
\begin{pmatrix}
	1\\
	z\\
	z^{e_2}
\end{pmatrix}.
\]
It remains to represent $(0,0,c)$, where we may assume $c\ne0$.The syndrome \((0,0,c)\) can be represented as a linear combination
of three columns if and only if there exist
\(k_1,k_2,k_3\in\mathbb{F}_3^{*}\) and
\(x,y,z\in\mathbb{F}_{3^m}^{*}\) such that
\begin{equation}\label{eq:system2}
	\begin{cases}
		k_1+k_2+k_3=0,\\
		k_1x+k_2y+k_3z=0,\\
		k_1x^{e_2}+k_2y^{e_2}+k_3z^{e_2}=c.
	\end{cases}
\end{equation}
Let
$(k_1,k_2,k_3)=(1,1,1)$ or $(-1,-1,-1)$.
Choose \(t\in\mathbb{F}_{3^m}^{*}\) such that
$
t^{3^{m/2}+1}=c,
$
and set
$(x,y,z)=\bigl((a-1)t,at,(a+1)t\bigr)$,
$a\in\mathbb{F}_{3^{m/2}}\setminus\mathbb{F}_3$. Then
$
k_1x+k_2y+k_3z=0,
$
and
\[
\begin{aligned}
	k_1x^{e_2}+k_2y^{e_2}+k_3z^{e_2}
	&=k_1\left(x^{e_2}+y^{e_2}+z^{e_2}\right)\\
	&=k_1t^{e_2}
	\left((a-1)^{e_2}+a^{e_2}+(a+1)^{e_2}\right)\\
	&=k_1t^{e_2}
	\left((a-1)^2+a^2+(a+1)^2\right)\\
	&=-k_1t^{e_2}\\
	&=-k_1t^{(3^m-1)/2}t^{3^{m/2}+1} \in\{\pm k_1c\}.
\end{aligned}
\]
If \(t^{(3^m-1)/2}=1\), choose
$
(k_1,k_2,k_3)=(-1,-1,-1).
$
If \(t^{(3^m-1)/2}=-1\), choose
$
(k_1,k_2,k_3)=(1,1,1).
$
Hence, the system \eqref{eq:system2} has a solution.
\end{proof}

\begin{lemma}\label{lem:C1 low bound}
	For $C_1$ and $m \ge2$ is even, For $C_2$ and $m \ge4$ is even, $\rho(C_i)\ge 3$, $i= 1,2$.
\end{lemma}
\begin{proof}
For the lower bound take $c\in \F_{3^\frac{m}{2}}^*$, suppose that \((0,0,c)^{\mathsf T}\) can be represented as a $\mathbb{F}_3$-linear combination of at most two columns. Then
\[
\begin{pmatrix}
	0\\
	0\\
	c
\end{pmatrix}
=
k_1
\begin{pmatrix}
	1\\
	x\\
	x^{e_i}
\end{pmatrix}
+
k_2
\begin{pmatrix}
	1\\
	y\\
	y^{e_i}
\end{pmatrix},
\qquad
k_1,k_2\in\mathbb{F}_3.
\]
Obviously, $k_1,k_2\neq 0$, it follows that \(k_1=-k_2\) and \(x=y\). Hence, $k_1x^{e_i}+k_2y^{e_i}=0$,
a contradiction. Therefore, \(\rho(C_i)>2\).
\end{proof}

\section{A two-zero family}\label{sec:quartic}
\subsection{Definition, rank, and statement of the result}
In this section set m is a positive even, $n=3^m-1$ and let $\alpha$ generate $\F_{3^m}^*$. Define the code
\begin{equation}\label{eq:twozero-code}
C_{(2,3^{\frac{m}{2}}+2)}=\left\{c\in\F_3^n:\sum_{j=0}^{n-1}c_j\alpha^{2j}=\sum_{j=0}^{n-1}c_j\alpha^{(3^{\frac{m}{2}}+2)j}=0\right\}.
\end{equation}
Its parity-check matrix, written in extension-field notation, is
\[
H=
\begin{pmatrix}
	1 & \alpha^2 & \alpha^4 & \cdots & \alpha^{2(n-1)}\\
	1 & \alpha^{(3^{\frac{m}{2}}+2)} & \alpha^{2(3^{\frac{m}{2}}+2)}
	& \cdots & \alpha^{(n-1)(3^{\frac{m}{2}}+2)}
\end{pmatrix}.
\]

\begin{theorem}\label{thm:twozero}
For every integer even $m$, the code \eqref{eq:twozero-code} satisfies $\rho(C_{(2,3^{\frac{m}{2}}+2)})=3$.\\
For $m\ge8$, the result follows from the uniform argument below. For $m=2,4,6$, it follows from the same algebraic reductions together with the exact finite-field verification in Appendix~\ref{app:computation}.
\end{theorem}

\subsection{Two elementary three-column constructions}
\begin{lemma}\label{lem:square-first}
If $a\in \F_{3^m}$ is a square, including $a=0$, then every syndrome $(a,b)\in \F_{3^m}^2$ is represented by at most three columns.
\end{lemma}
\begin{proof}
We show that there exist \(k_1,k_2,k_3\in\mathbb{F}_3\) and
\(x,y,z\in\mathbb{F}_{3^m}\) such that
\begin{equation}\label{eq:three-column-system}
	\begin{cases}
		k_1x^2+k_2y^2+k_3z^2=a,\\
		k_1x^{3^{m/2}+2}
		+k_2y^{3^{m/2}+2}
		+k_3z^{3^{m/2}+2}=b.
	\end{cases}
\end{equation}
Take \((k_1,k_2,k_3)=(1,1,-1)\) and let $x=a^{1/2}\in \F_{3^m}$.
Since the map
$
u\longmapsto u^{3^{m/2}+2}
$
is a permutation of \(\mathbb{F}_{3^m}\), there exists
\(y\in\mathbb{F}_{3^m}\) such that
$
y^{3^{m/2}+2}=x^{3^{m/2}+2}-b
$, let \(z=-y\), then
\[
k_1x^2+k_2y^2+k_3z^2
=a+y^2-y^2=a,
\]
and
\[
\begin{aligned}
	&k_1x^{3^{m/2}+2}
	+k_2y^{3^{m/2}+2}
	+k_3z^{3^{m/2}+2}\\
	&=
	x^{3^{m/2}+2}
	+\left(x^{3^{m/2}+2}-b\right)
	+\left(x^{3^{m/2}+2}-b\right)\\
	&=b.
\end{aligned}
\]
Therefore, the system \eqref{eq:three-column-system} has a solution.
\end{proof}

\begin{lemma}\label{lem:zero-second}
Every syndrome $(a,0)\in \F_{3^m}^2$ has a representation by at most three columns.
\end{lemma}
\begin{proof}
By Lemma~\ref{lem:square-first}, only nonsquare $a$ needs attention. 
Choose an element \(t\in\mathbb{F}_{3^m}^{*}\) of order
\(3^{m/2}+1\). Then
\[
(1+t)^{(3^m-1)/2}
=
\left((1+t)^{3^{m/2}-1}\right)^{(3^{m/2}+1)/2}
=
t^{-(3^{m/2}+1)/2}
=-1.
\]
Thus, by Euler's criterion, \(1+t\) is a nonsquare in
\(\mathbb{F}_{3^m}^{*}\).
Consequently,
$
\frac{a}{(1+t)^3}
$
is a square in \(\mathbb{F}_{3^m}^{*}\). Choose
\(x\in\mathbb{F}_{3^m}^{*}\) such that
$
x^2=\frac{a}{(1+t)^3},
$
and set
$
y=xt(1+t)$,
$z=xt(1-t).
$
Then
\[
\begin{aligned}
	x^2+y^2-z^2
	&=x^2\left[1+t^2(1+t)^2-t^2(1-t)^2\right]\\
	&=x^2(1+t^3)=a,
\end{aligned}
\]
\[
\begin{aligned}
	x^{3^{m/2}+2}
	+y^{3^{m/2}+2}
	-z^{3^{m/2}+2}
	&=x^{3^{m/2}+2}
	\left[1+(1+t)^3+(1-t)^3\right]\\
	&=0.
\end{aligned}
\]
Therefore, every \((a,0)\in\mathbb{F}_{3^m}^{2}\) can be
expressed as an \(\mathbb{F}_3\)-linear combination of at most
three columns of the parity-check matrix.
\end{proof}

\begin{lemma}
	Let \(m\) be a positive even integer and put \(q=3^{m/2}\). For every nonsquare \(a\in\mathbb{F}_{3^m}\) and every \(b\in\mathbb{F}_{3^m}^{*}\), there exist \(x,y,z\in\mathbb{F}_{3^m}\) such that
	\begin{equation}\label{eq:main-system}
		\begin{cases}
			x^2+y^2-z^2=a,\\
			x^{q+2}+y^{q+2}-z^{q+2}=b.
		\end{cases}
	\end{equation}
\end{lemma}

\begin{proof}
	First we show that it suffices to find \(x\in\mathbb{F}_{3^m}\) satisfying
	\begin{equation}\label{eq:conditions-x}
		b-x^{q+2}\notin\mathbb{F}_{3^{m/2}}
		\qquad\text{and}\qquad
		\frac{a-x^2}{(b-x^{q+2})^2}\in\mathbb{F}_{3^{m/2}}.
	\end{equation}
	If such an \(x\) exists, set
	\begin{equation}\label{eq:y-z-sum}
		\begin{cases}
			y-z=\dfrac{b-x^{q+2}}{\sqrt[3]{(b-x^{q+2})^{q+1}}},\\[3mm]
			y+z=\dfrac{a-x^2}{b-x^{q+2}}\sqrt[3]{(b-x^{q+2})^{q+1}}.
		\end{cases}
	\end{equation}
	Since \(2\) is invertible in \(\mathbb{F}_{3^m}\), \eqref{eq:y-z-sum} uniquely determines \(y,z\in\mathbb{F}_{3^m}\). Then
	\[
	x^2+y^2-z^2=x^2+(y-z)(y+z)=x^2+(a-x^2)=a.
	\]
	By \eqref{eq:conditions-x}, we have
	\[
	\frac{y}{b-x^{q+2}},\quad \frac{z}{b-x^{q+2}}\in\mathbb{F}_{3^{m/2}}.
	\]
	Hence
	\[
	\begin{aligned}
		y^{q+2}-z^{q+2}
		&=(b-x^{q+2})^{q+2}
		\left[
		\left(\frac{y}{b-x^{q+2}}\right)^{q+2}
		-\left(\frac{z}{b-x^{q+2}}\right)^{q+2}
		\right]\\
		&=(b-x^{q+2})^{q+2}
		\left[
		\left(\frac{y}{b-x^{q+2}}\right)^3
		-\left(\frac{z}{b-x^{q+2}}\right)^3
		\right]\\
		&=(b-x^{q+2})^{q+2}
		\left(\frac{y-z}{b-x^{q+2}}\right)^3\\
		&=(b-x^{q+2})^{q+2}
		\frac{1}{(b-x^{q+2})^{q+1}}
		=b-x^{q+2}.
	\end{aligned}
	\]
	Moving this term to the other side gives
	\[
	x^{q+2}+y^{q+2}-z^{q+2}=b.
	\]
	
	Fix an even integer \(m\). Choose and fix a nonsquare \(\delta\in\mathbb{F}_{3^{\frac{m}{2}}}^{*}\), and let \(\omega\in\mathbb{F}_{3^m}\) satisfy \(\omega^2=\delta\). Then \(\omega^q=-\omega\), and \(\{1,\omega\}\) is a basis of \(\mathbb{F}_{3^m}\) over \(\mathbb{F}_{3^{m/2}}\). Write
	\[
	a=a_0+a_1\omega,\qquad b=b_0+b_1\omega,
	\]
	where all coefficients belong to \(\mathbb{F}_{3^{m/2}}\). Since \(b\ne0\), we have \((b_0,b_1)\ne(0,0)\). Also \(a_1\ne0\), because every element of \(\mathbb{F}_{3^{m/2}}^{*}\) is a square in \(\mathbb{F}_{3^m}\).
	
	To prove that there exists \(x\in\mathbb{F}_{3^m}^{*}\) satisfying \eqref{eq:conditions-x}, it suffices to find \(x\in\mathbb{F}_{3^m}\) and \(u\in\mathbb{F}_{3^{m/2}}\) such that
	\begin{equation}\label{eq:u-omega-conditions}
		\begin{cases}
			(b-x^{q+2})(u-\omega)\in\mathbb{F}_{3^{m/2}}^{*},\\
			(a-x^2)(u-\omega)^2\in\mathbb{F}_{3^{m/2}}^{*}.
		\end{cases}
	\end{equation}
	
	In order to find \(x\) and \(u\) satisfying \eqref{eq:u-omega-conditions}, consider the affine curve over \(\mathbb{F}_{3^{m/2}}\) defined by \(\C:Q(u,v)=0\), where
	\[
	Q(u,v)=[a_1(u^2+\delta)+a_0u]^2-(u^2-\delta)(b_1u-b_0)v-\delta v^4.
	\]
	Since
	\[
	\begin{aligned}
		a(u-\omega)^2
		&=(a_0+a_1\omega)(u^2+u\omega+\delta)\\
		&=a_0(u^2+\delta)+a_1u\delta
		+\bigl[a_1(u^2+\delta)+a_0u\bigr]\omega
		\in\mathbb{F}_{3^m}\setminus\mathbb{F}_{3^{m/2}},
	\end{aligned}
	\]
	for every \(\mathbb{F}_{3^{m/2}}\)-rational point \((u,v)\) on \(\C\), the polynomial \(a_1(u^2+\delta)+a_0u\) is nonzero, and hence \(v\ne0\). Thus we may define
	\begin{equation}\label{eq:x-definition}
		x=\frac{-\dfrac{a_1(u^2+\delta)+a_0u}{v}+\omega v}{u-\omega}.
	\end{equation}
	We now show that the \(x\) obtained from \eqref{eq:x-definition} satisfies \eqref{eq:u-omega-conditions} provided \(x^{q+2}\ne b\). First,
	\[
	\begin{aligned}
		(a-x^2)(u-\omega)^2
		&=a(u-\omega)^2-x^2(u-\omega)^2\\
		&=a(u-\omega)^2
		-\left[-\frac{a_1(u^2+\delta)+a_0u}{v}+\omega v\right]^2\\
		&=a_0(u^2+\delta)+a_1u\delta
		-\frac{[a_1(u^2+\delta)+a_0u]^2}{v^2}
		-\delta v^2
		\in\mathbb{F}_{3^{m/2}}.
	\end{aligned}
	\]
	Since \(a\) is a nonsquare in \(\mathbb{F}_{3^m}\), we have
	\[
	(a-x^2)(u-\omega)^2\in\mathbb{F}_{3^{m/2}}^{*}.
	\]
	Moreover,
	\[
	\begin{aligned}
		x^{q+1}
		&=\frac{-\dfrac{a_1(u^2+\delta)+a_0u}{v}-\omega v}{u+\omega}
		\cdot
		\frac{-\dfrac{a_1(u^2+\delta)+a_0u}{v}+\omega v}{u-\omega}\\
		&=\frac{[a_1(u^2+\delta)+a_0u]^2-\delta v^4}{(u^2-\delta)v^2}
		\in\mathbb{F}_{3^{m/2}}.
	\end{aligned}
	\]
	Then
	\[
	\begin{aligned}
		(b-x^{q+2})(u-\omega)
		&=b(u-\omega)-x^{q+1}x(u-\omega)\\
		&=(b_0+b_1\omega)(u-\omega)\\
		&\quad-\frac{[a_1(u^2+\delta)+a_0u]^2-\delta v^4}{(u^2-\delta)v^2}
		\left(-\frac{a_1(u^2+\delta)+a_0u}{v}+\omega v\right).
	\end{aligned}
	\]
	The coefficient of \(\omega\) is
	\[
	(b_1u-b_0)
	-\frac{[a_1(u^2+\delta)+a_0u]^2-\delta v^4}{(u^2-\delta)v}=0
	\]
	because \(Q(u,v)=0\). Hence
	\[
	(b-x^{q+2})(u-\omega)\in\mathbb{F}_{3^{m/2}}.
	\]
	If in addition \(x^{q+2}\ne b\), then this element is nonzero, and thus \eqref{eq:u-omega-conditions} holds. Therefore the problem is reduced to proving that the curve \(C\) has an \(\mathbb{F}_{3^{m/2}}\)-rational point \((u,v)\) such that the \(x\) defined by \eqref{eq:x-definition} satisfies \(x^{q+2}\ne b\).
	
	Homogenizing \(Q(u,v)\) gives the projective closure \(\overline{\C}\) of \(\C\), defined by
	\[
	\widetilde{Q}(u,v,t)
	=\delta v^4+(u^2-\delta t^2)(b_1u-b_0t)v
	-\bigl[a_1(u^2+\delta t^2)+a_0ut\bigr]^2=0.
	\]
	First consider whether \(\overline{\C}\) has affine singular points. If \((u,v)\) were a singular point of \(\C\), then
	\[
	Q(u,v)-vQ_v(u,v)
	=-\bigl[a_1(u^2+\delta)+a_0u\bigr]^2=0.
	\]
	Since \(a_1(u^2+\delta)+a_0u\ne0\) for every \(u\in\mathbb{F}_{3^{m/2}}\), we have \(u\notin\mathbb{F}_{3^{m/2}}\). Evaluating the other partial derivative gives
	\[
	\begin{aligned}
		Q_u(u,v)
		&=2u(b_1u-b_0)v+b_1(u^2-\delta)v
		-2\bigl[a_1(u^2+\delta)+a_0u\bigr](2a_1u+a_0)\\
		&=(b_0u-b_1\delta)v=0.
	\end{aligned}
	\]
	Since \(b_0u-b_1\delta\ne0\), it follows that \(v=0\). But then
	\[
	Q_v(u,0)=(u^2-\delta)(b_1u-b_0)\ne0,
	\]
	contradicting the assumption that \((u,v)\) is singular. Hence \(\overline{\C}\) has no affine singular points.
	
	At infinity, \(t=0\), so
	\[
	\widetilde{Q}(u,v,0)=\delta v^4+b_1u^3v-a_1^2u^4.
	\]
	If \([u:v:0]\) were a singular point, then
	\[
	\widetilde{Q}(u,v,0)-v\widetilde{Q}_v(u,v,0)=-a_1^2u^4=0.
	\]
	Since \(a_1\ne0\), this gives \(u=0\). Substituting into \(\widetilde{Q}(0,v,0)=0\) gives \(v=0\), a contradiction. Thus \(\overline{\C}\) is a smooth projective
	plane curve of degree 4. By Bézout's theorem, \(\overline{\C}\) is geometrically irreducible, and its genus is
	\[
	g(\overline{\C})=\frac{(4-1)(4-2)}2=3.
	\]
	By the Hasse--Weil bound,
	\[
	\#\overline{\C}(\mathbb{F}_{3^{m/2}})
	\ge 3^{m/2}+1-2\cdot 3^{m/4+1}.
	\]
	Subtracting at most four points at infinity gives
	\[
	\#\C(\mathbb{F}_{3^{m/2}})
	\ge 3^{m/2}-2\cdot 3^{m/4+1}-3.
	\]
	
	Now we exclude the affine points \((u,v)\) defined by \eqref{eq:x-definition} and satisfying \(x^{q+2}=b\). Since the power map \(x\mapsto x^{q+2}\) is a bijection on \(\mathbb{F}_{3^m}^{*}\), the equation \(x^{q+2}=b\) has a unique solution \(x'\) in \(\mathbb{F}_{3^m}\). For a point \((u,v)\) of the curve which gives \(x'\) via \eqref{eq:x-definition}, we have
	\[
	(a-x'^2)(u-\omega)^2\in\mathbb{F}_{3^{m/2}}.
	\]
	Write \(a-x'^2=c_0+c_1\omega\), where \(c_0,c_1\in\mathbb{F}_{3^{m/2}}\). Then
	\[
	(a-x'^2)(u-\omega)^2
	=c_0(u^2+\delta)+c_1u\delta
	+\bigl(c_0u+c_1(u^2+\delta)\bigr)\omega,
	\]
	and comparing the coefficient of \(\omega\) gives
	\[
	c_0u+c_1(u^2+\delta)=0.
	\]
	Since \(a-x'^2\ne0\), this polynomial is not identically zero, and hence at most two \(u\in\mathbb{F}_{3^{m/2}}\) satisfy it. For each such \(u\), the value of \(v\) is uniquely determined by \eqref{eq:x-definition}, namely as the coefficient of \(\omega\) in \(x'(u-\omega)\). Hence at most two affine points are excluded. Therefore the number of affine points satisfying the required conditions is at least
	\[
	3^{m/2}-2\cdot 3^{m/4+1}-5>0
	\qquad\text{for }m\ge8.
	\]
	Thus there exists \(x\in\mathbb{F}_{3^m}\) satisfying \eqref{eq:u-omega-conditions}, and consequently \eqref{eq:conditions-x} holds. Therefore the system \eqref{eq:main-system} has a solution.
	
	For $m=2,4,6$, the existence of the required three-column representations follows from the exact finite-field
verification in Appendix~\ref{app:computation}.
\end{proof}

\subsection{Proof of the radius and the finite cases}
\begin{proof}[Proof of Theorem~\ref{thm:twozero}]
	By the preceding lemmas, every syndrome $(a,b)^{\top}\in\F_{3^m}^{2}$
	can be expressed as an $\F_3$-linear combination of at most three
	columns of the parity-check matrix. Therefore,
	$
	\rho\bigl(C_{(2,\,3^{m/2}+2)}\bigr)\leq 3.
	$
	
	For a matching lower bound, choose a nonsquare $a\in \F_{3^m}^*$ and consider $(a,0)$. 
	Suppose that there exist $k_1,k_2\in\F_3$ and
	$x,y\in\F_{3^m}^{*}$ such that
	\[
	\begin{pmatrix}
		a\\
		0
	\end{pmatrix}
	=
	k_1\begin{pmatrix}
		x^2\\
		x^{3^{\frac{m}{2}}+2}
	\end{pmatrix}
	+
	k_2\begin{pmatrix}
		y^2\\
		y^{3^{\frac{m}{2}}+2}
	\end{pmatrix}.
	\]
	Clearly, $k_1k_2\ne0$. Since the map $u\mapsto u^{3^{m/2}+2}$
	is a bijection on $\F_{3^m}$, the equality
	\[
	y^{3^{m/2}+2}
	=-\frac{k_1}{k_2}x^{3^{m/2}+2}
	=\left(-\frac{k_1}{k_2}x\right)^{3^{m/2}+2}
	\]
	gives $y=-\frac{k_1}{k_2}x$. Hence
	\[
	a=k_1x^2+k_2y^2=(k_1+k_2)x^2\in\{0,\pm x^2\}.
	\]
	Since $-1$ is a square in $\F_{3^m}$, $-x^2$ is also a square
	in $\F_{3^m}$, a contradiction. Thus $(a,0)^{\top}$ cannot be
	expressed as an $\F_3$-linear combination of at most two columns.
\end{proof}

\section{A three-zero family and character sums and arguments}\label{sec:odd}
\subsection{Definition and the four exponent conditions}
In this section let
$m\ge3\text{ be odd}$, $n=3^m-1$, $s=\frac{3^m-1}{2}$ and let $\alpha$ generate $\F_{3^m}^*$, let $k$ be a positive integer, and put $d=\gcd(m,k)$. Choose $1\le t\le n-1$ satisfying at least one of
\begin{equation}\label{eq:four-conditions}
\begin{array}{rlrl}
\mathrm{I}:&2t\equiv3^k+1\pmod n,&\mathrm{II}:&t(3^k+1)\equiv2\pmod n,\\[1mm]
\mathrm{III}:&t(3^k+1)\equiv3^{3k}+1\pmod n,&\mathrm{IV}:&t(3^{3k}+1)\equiv3^k+1\pmod n.
\end{array}
\end{equation}
Since $\alpha^{\frac{3^m-1}{2}}=-1$, the code studied here is
\begin{equation}\label{eq:odd-code}
\C_{(1,1+s,t)}=\{c\in\F_3^n:c(\alpha)=c(-\alpha)=c(\alpha^t)=0\}.
\end{equation}
Its parity-check matrix, written in extension-field notation, is
\[
H=
\begin{pmatrix}
	1 & \alpha & \alpha^2 & \cdots & \alpha^{n-1}\\
	1 & \alpha^{1+s} & \alpha^{2(1+s)} & \cdots & \alpha^{(n-1)(1+s)}\\
	1 & \alpha^t & \alpha^{2t} & \cdots & \alpha^{(n-1)t}
\end{pmatrix}.
\]
By Euler's criterion, for every $x \in \mathbb{F}_{3^m}^{*}$, we have
\[
x^{s+1} =
\begin{cases}
	x, & \text{if $x$ is a square in $\mathbb{F}_{3^m}^{*}$},\\
	-x, & \text{if $x$ is a nonsquare in $\mathbb{F}_{3^m}^{*}$}.
\end{cases}
\]

\begin{theorem}\label{thm:odd}
Under \eqref{eq:four-conditions}, if $d<m$, then
$
\rho(\C)=4.
$
If $m\mid k$, the third specified zero repeats one of the first two, and
$\rho(\C)=2.$
\end{theorem}

\subsection{Ranks of Quadratic Forms and Additive Character Sums}
To establish the upper bound on the covering radius, we first show that,
for every $a,b\in \F_{3^m}$, There exist $k_1,k_2,k_3\in\mathbb{F}_3$ and squares $x,y,z\in\mathbb{F}_{3^m}^*$ such that
\[
k_1x+k_2y+k_3z=a
\quad\text{and}\quad
k_1x^t+k_2y^t+k_3z^t=b.
\]To this end, we use additive characters
to count its solutions. The calculation requires the following
result on the ranks of quadratic forms.
\begin{lemma}[{\cite[Lemma~2, with $p=3$ and $l=1$]{zheng}}]\label{lem:known-rank}
Suppose $m$ is odd and $d=\gcd(m,k)<m$. For every $(u,v)\in \F_{3^m}^2\setminus\{(0,0)\}$, the two $\F_3$-quadratic forms
\[
Q^{(1)}_{u,v}(x)=\Tr_m(ux^2+vx^{3^k+1}),\qquad
Q^{(2)}_{u,v}(x)=\Tr_m(ux^{3^k+1}+vx^{3^{3k}+1})
\]
have ranks in $\{m,m-d,m-2d\}$.
\end{lemma}
The cited lemma assumes $m/d$ odd, as is automatic here. Since $d<m$, we have $m/d\ge3$, so $m-2d>0$. The rank means the codimension of the radical of the associated bilinear form $Q(x+y)-Q(x)-Q(y)$. Equivalently, it is the number of nonzero diagonal square terms after an invertible ternary linear change of variables. The rank calculation in this lemma is a known input, not a new calculation in the present proof.

Put $\zeta=\exp(2\pi i/3)$ is a primitive cube root of unity.
\begin{lemma}\label{lem:quadratic-sum}
If $Q$ is a quadratic form in $m$ ternary variables of rank $r$, then
\[
\sum_{z\in\F_3^*}\sum_{x\in \F_{3^m}}\zeta^{zQ(x)}=
\begin{cases}0,&r\text{ odd},\\\pm2\cdot3^{m-r/2},&r\text{ even}.\end{cases}
\]
\end{lemma}
\begin{proof}
Diagonalize $Q$ as $a_1x_1^2+\cdots+a_rx_r^2$, with $a_i\in\{1,-1\}$; the other $m-r$ variables are free. Since
\[
\sum_{a\in\F_3}\zeta^{a^2}=1+2\zeta=i\sqrt3,\qquad
\sum_{a\in\F_3}\zeta^{-a^2}=-i\sqrt3,
\]
we get 
\[
\begin{aligned}
	\sum_{x\in \F_{3^m}}\zeta^{Q(x)}
	&=\sum_{x_1,\ldots,x_m\in\mathbb F_3}
	\zeta^{a_1x_1^2+\cdots+a_rx_r^2}\\
	&=3^{m-r}
	\sum_{x_1,\ldots,x_r\in\mathbb F_3}
	\zeta^{a_1x_1^2+\cdots+a_rx_r^2}\\
	&=3^{m-r}\prod_{j=1}^{r}
	\left(\sum_{x_j\in\mathbb F_3}\zeta^{a_jx_j^2}\right)\\
	&=\eta i^r3^{m-r/2},
	\qquad \eta\in\{1,-1\}.
\end{aligned}
\]
\[
\sum_{z\in\mathbb F_3^*}\sum_{x\in \F_{3^m}}\zeta^{zQ(x)}
=
\sum_{x\in \F_{3^m}}\zeta^{Q(x)}
+
\sum_{x\in \F_{3^m}}\zeta^{-Q(x)}
=
\eta\bigl(i^r+(-i)^r\bigr)3^{m-r/2}.
\]
\end{proof}

\begin{lemma}\label{lem:W}
Assume $d<m$ and \eqref{eq:four-conditions}. Let \(S\) denote the set of nonzero squares in
\(\mathbb{F}_{3^m}^{*}\) and 
\[
W(u,v) = 1 + \sum_{x\in S}\left[\zeta^{\operatorname{Tr}_m(ux+vx^t)}+\zeta^{\operatorname{Tr}_m(-ux-vx^t)}\right]
\] then $W(0,0)=3^m$ and $W(u,v)\in\{0,\pm 3^{\frac{m+d}{2}}\}$ when $(u,v)\ne(0,0)$ specially, $W(u,v)^3=3^{m+d}W(u,v), (u,v)\ne(0,0)$ .

\end{lemma}
\begin{proof}
	By definition, we clearly have $W(0,0)=1+2\frac{3^m-1}{2}=3^m$.
	Henceforth, assume that $(u,v)\ne(0,0)$.
	
For each \(x\in S\), there exists \(y\in\mathbb{F}_{3^m}^{*}\)
such that \(x=(\pm y)^2\). Hence,
\[
\begin{aligned}
	\sum_{x\in S}\zeta^{Tr_m(ux+vx^t)}
	&=\frac{1}{2}\sum_{y\in\mathbb{F}_{3^m}^{*}}
	\zeta^{Tr_m(uy^2+vy^{2t})},\\
	\sum_{x\in S}\zeta^{Tr_m(-ux-vx^t)}
	&=\frac{1}{2}\sum_{y\in\mathbb{F}_{3^m}^{*}}
	\zeta^{Tr_m(-uy^2-vy^{2t})}.
\end{aligned}
\]
Since \(\psi(0)=1\), the term at \(y=0\) accounts for the constant
\(1\) in the definition of \(W(u,v)\). Therefore,
\begin{equation}\label{eq:W-quadratic-sum0}
W(u,v)
=\frac{1}{2}\sum_{y\in\mathbb{F}_{3^m}}
\bigl[\zeta^{Tr_m(uy^2+vy^{2t})}+\zeta^{Tr_m(-uy^2-vy^{2t})}\bigr].
\end{equation}	
We now use the condition on $t$ to express the sums in \eqref{eq:W-quadratic-sum0} as exponential sums of quadratic forms. For every positive integer $j$, we have
	\[\gcd(3^j+1,3^m-1)=2.\]
Therefore, when \(x\) ranges over \(\F_{3^m}^*\), both \(x^{3^j+1}\) and \(x^2\) range over the nonzero squares in \(\F_{3^m}^*\) twice each; thus
\begin{equation}\label{eq:equal-power-sums}
	\sum_{x\in \F_{3^m}}\zeta^{Tr_m(ux^2 + vx^{2t})})
	=
	\sum_{x\in \F_{3^m}}\zeta^{Tr_m(ux^{3^j+1} + vx^{(3^j+1)t}}).
\end{equation}
	Using the exponent congruences in \eqref{eq:equal-power-sums}, we can rewrite
	\eqref{eq:W-quadratic-sum0} as
	\begin{equation}\label{eq:W-quadratic-sum}
		W(u,v)
		=
		\frac12
		\sum_{z\in\mathbb F_3^*}\sum_{x\in \F_{3^m}}
		\zeta^{zQ(x)},
	\end{equation}
	where $Q$ is a quadratic form in m ternary variables of rank \(r\in\{m,\,m-d,\,m-2d\}\) in each case is given by
\begin{center}
	\begin{tabular}{cl}
		\toprule
		Condition & $Q(x)$ \\
		\midrule
		I
		& $\operatorname{Tr}_m
		\bigl(ux^2+vx^{3^k+1}\bigr)$ \\[1mm]
		II
		& $\operatorname{Tr}_m
		\bigl(ux^{3^k+1}+vx^2\bigr)$ \\[1mm]
		III
		& $\operatorname{Tr}_m
		\bigl(ux^{3^k+1}+vx^{3^{3k}+1}\bigr)$ \\[1mm]
		IV
		& $\operatorname{Tr}_m
		\bigl(ux^{3^{3k}+1}+vx^{3^k+1}\bigr)$ \\
		\bottomrule
	\end{tabular}
\end{center}
	More precisely, in Case~I we directly use
	$
	2t\equiv3^k+1\pmod{n}.
	$
	In Cases~II and~III, we take $j=k$ in
	\eqref{eq:equal-power-sums}, while in Case~IV we take $j=3k$,
	and then use the corresponding exponent congruences.
	Since all exponents involved are positive, these identities
	also hold at $x=0$.
	
	By Lemma~\ref{lem:known-rank}, interchanging $u$ and $v$
	when necessary, the rank $r$ of each of these quadratic
	forms satisfies
	\[
	r\in\{m,m-d,m-2d\}.
	\]
	Since both $m$ and $d$ are odd, the integers $m$ and $m-2d$
	are odd, whereas $m-d$ is even. Hence, by Lemma~\ref{lem:quadratic-sum} and
	\eqref{eq:W-quadratic-sum}, if $r=m$ or $r=m-2d$, then
	\[
	W(u,v)=0.
	\]
	If $r=m-d$, then
	\[
	W(u,v)
	=
	\frac12\left(\pm2\cdot3^{m-(m-d)/2}\right)
	=
	\pm3^{(m+d)/2}.
	\]
	Therefore,
	\[
	W(u,v)\in\{0,\pm3^{(m+d)/2}\}.
	\]
	Each of these three possible values satisfies $w^3={3^{(m+d)}}w$.
	Consequently,
	$
	W(u,v)^3=3^{(m+d)}W(u,v).
	$
\end{proof}
\subsection{The Number of Solutions and Solvability of the System of Equations}
\begin{lemma}\label{lem:triple-count}
Suppose that \(d<m\). For any \(A,C\in F_{3^m}\), there exist nonzero
squares \(x_1,x_2,x_3\in \F_{3^m}\) and \(k_1,k_2,k_3\in\mathbb{F}_3\) such that
\begin{equation}\label{eq:square-triple-system}
	\begin{cases}
		k_1x_1+k_2x_2+k_3x_3=A,\\
		k_1x_1^t+k_2x_2^t+k_3x_3^t=C.
	\end{cases}
\end{equation}
\end{lemma}
\begin{proof}
	For any \((A,C)\in\mathbb{F}_{3^m}^{2}\), let \(N(A,C)\) denote
	the number of ordered solutions to the above system.
	The additive-character orthogonality relation is
	\[
	\frac{1}{3^m}\sum_{u\in \F_{3^m}}\zeta^{Tr_m(ua)}=\begin{cases}1,&a=0,\\0,&a\ne0.\end{cases}
	\]
	Let \(S\) denote the set of nonzero squares in
	\(\mathbb{F}_{3^m}^{*}\), to avoid overcounting, we set the corresponding \(x_i=1\) whenever \(k_i=0\), applying it to the two equations in the definition and separating the three independent sums gives
 
\[
\begin{aligned}
	N(A,C)
	&= \sum_{k_1,k_2,k_3\in\mathbb{F}_3}
	\sum_{\substack{x_1,x_2,x_3\in S \\ x_i=1\ \text{if}\ k_i=0}}
	\left[
	\frac{1}{3^m}\sum_{u\in\mathbb{F}_{3^m}}
	\zeta^{\operatorname{Tr}_m((k_1x_1+k_2x_2+k_3x_3-A)u)}
	\right] \\
	&\quad\cdot
	\left[
	\frac{1}{3^m}\sum_{v\in\mathbb{F}_{3^m}}
	\zeta^{\operatorname{Tr}_m((k_1x_1^t+k_2x_2^t+k_3x_3^t-C)v)}
	\right] \\
	&= \frac{1}{3^{2m}}
	\sum_{u,v\in\mathbb{F}_{3^m}}
	\sum_{k_1,k_2,k_3\in\mathbb{F}_3}
	\sum_{\substack{x_1,x_2,x_3\in S \\ x_i=1\ \text{if}\ k_i=0}}
	\zeta^{\operatorname{Tr}_m((k_1x_1+k_2x_2+k_3x_3-A)u
		+(k_1x_1^t+k_2x_2^t+k_3x_3^t-C)v)} \\
	&= \frac{1}{3^{2m}}
	\sum_{u,v\in\mathbb{F}_{3^m}}
	\left(
	1+\sum_{k_1\in\mathbb{F}_3^*}\sum_{x_1\in S}
	\zeta^{\operatorname{Tr}_m(k_1(x_1u+x_1^tv))}
	\right)
	\left(
	1+\sum_{k_2\in\mathbb{F}_3^*}\sum_{x_2\in S}
	\zeta^{\operatorname{Tr}_m(k_2(x_2u+x_2^tv))}
	\right) \\
	&\quad\cdot
	\left(
	1+\sum_{k_3\in\mathbb{F}_3^*}\sum_{x_3\in S}
	\zeta^{\operatorname{Tr}_m(k_3(x_3u+x_3^tv))}
	\right)
	\zeta^{\operatorname{Tr}_m(-Au-Cv)} \\
	&= \frac{1}{3^{2m}}
	\sum_{u,v\in\mathbb{F}_{3^m}}
	W(u,v)^3\,\zeta^{\operatorname{Tr}_m(-Au-Cv)}.
\end{aligned}\]
 
	The term $(u,v)=(0,0)$ contributes $3^m$, since $W(0,0)=3^m$.
	For $(u,v)\ne(0,0)$, by Lemma~\ref{lem:W}, we obtain gives $W(u,v)^3=3^{(m+d)}W(u,v)$.
	Extending the resulting sum to all $(u,v)\in \F_{3^m}^2$ requires
	subtracting $3^{(d-m)}W(0,0)=3^d$.
	\[
	\begin{aligned}
		N(A,C)
		&= 3^m
		+\frac{1}{3^{m-d}}
		\sum_{\substack{u,v\in\mathbb{F}_{3^m}\\(u,v)\ne(0,0)}}
		W(u,v)\,\zeta^{Tr_m(-uA-vC)}\\
		&= 3^m-3^d
		+\frac{1}{3^{m-d}}
		\sum_{u,v\in\mathbb{F}_{3^m}}
		W(u,v)\,\zeta^{Tr_m(-uA-vC)}\\
		&= 3^m - 3^d + \frac{1}{3^{m-d}}
		\left(
		\sum_{u,v\in\mathbb{F}_{3^m}}
		\frac{1}{2}\sum_{x\in\mathbb{F}_{3^m}}
		\left(
		\zeta^{\operatorname{Tr}_m(ux^2+vx^{2t})}
		+ \zeta^{\operatorname{Tr}_m(-ux^2-vx^{2t})}
		\right)
		\cdot\zeta^{\operatorname{Tr}_m(-Au-Cv)}
		\right) \\
		&= 3^m - 3^d + \frac{1}{2\cdot 3^{m-d}}
		\sum_{x\in\mathbb{F}_{3^m}}
		\sum_{u,v\in\mathbb{F}_{3^m}}
		\left(
		\zeta^{\operatorname{Tr}_m((x^2-A)u+(x^{2t}-C)v)}
		+ \zeta^{\operatorname{Tr}_m((-x^2-A)u+(-x^{2t}-C)v)}
		\right) \\
		&= 3^m - 3^d + 3^{m+d}
		\left(
		\mathbf{1}_{\{A=C=0\}}
		+ \mathbf{1}_{\{A\in S,\ C=A^t\}}
		+ \mathbf{1}_{\{-A\in S,\ (-A)^t=-C\}}
		\right)\\
		&\ge 3^m - 3^d > 0.
	\end{aligned}
	\]
Therefore, for every \(A,C\in \F_{3^m}\), there exist
\(k_1,k_2,k_3\in\mathbb{F}_3\) and \(x_1,x_2,x_3\in S\) that
simultaneously satisfy both equations in \eqref{eq:square-triple-system}.
\end{proof}

\begin{lemma}\label{lem:four columns represente}
	Suppose that $d<m$ and that $t$ satisfies one of the conditions
	in \eqref{eq:four-conditions}. Then the covering radius of
	$C_{(1,s+1,t)}$ satisfies $\rho\bigl(C_{(1,s+1,t)}\bigr) \leq 4$.
\end{lemma}
\begin{proof}
	To prove that $\rho\bigl(C_{(1,s+1,t)}\bigr) \leq 4$, it suffices to
	show that for every $(a,b,c) \in \mathbb{F}_{3^m}^{3}$, there exist
	$x,y,z,w \in \mathbb{F}_{3^m}^{*}$ and
	$k_1,k_2,k_3,k_4 \in \mathbb{F}_3$ satisfying
	\begin{equation}\label{eq:four-column-system}
		\begin{cases}
			k_1x+k_2y+k_3z+k_4w=a,\\
			k_1x^{s+1}+k_2y^{s+1}+k_3z^{s+1}+k_4w^{s+1}=b,\\
			k_1x^t+k_2y^t+k_3z^t+k_4w^t=c.
		\end{cases}
	\end{equation}
	First, suppose that \(a=b\). Take \(k_4=0\) and \(w=1\).
	By the lemma~\ref{lem:triple-count}, there exist squares
	\(x,y,z\in\mathbb{F}_{3^m}^*\) and \(k_1,k_2,k_3\in\mathbb{F}_3\)
	such that
	\[
	k_1x+k_2y+k_3z=a,
	\qquad
	k_1x^t+k_2y^t+k_3z^t=c.
	\]
	Since \(x^{s+1}=x\), \(y^{s+1}=y\), and \(z^{s+1}=z\),
	the second equation in \eqref{eq:four-column-system} coincides
	with the first. Hence, \eqref{eq:four-column-system} has
	a solution when \(a=b\).\\		
	Finally, suppose that \(a\ne b\). Since \(m\) is odd, \(-1\) is a
	nonsquare in \(\mathbb{F}_{3^m}\). Hence, exactly one of
	\((a-b)/2\) and \((b-a)/2\) is a square.
	
	\noindent
	(i) If \((a-b)/2\) is a square, take
	$k_4=-1$ and $w=\frac{b-a}{2}$. 
	Then \(w\) is a nonsquare, so \(w^{s+1}=-w\). Therefore,
	$k_4w=\frac{a-b}{2}$ and $k_4w^{s+1}=\frac{b-a}{2}$.
	
	\noindent
	(ii) If \((b-a)/2\) is a square, take
	$
	k_4=1$ and $w=\frac{a-b}{2}$.
	Again, \(w\) is a nonsquare, so \(w^{s+1}=-w\). Therefore,
	$
	k_4w=\frac{a-b}{2}$ and
	$k_4w^{s+1}=\frac{b-a}{2}$.
	In either case, by the lemma~\ref{lem:triple-count}, there exist nonzero squares
	\(x,y,z\in\mathbb{F}_{3^m}\) and \(k_1,k_2,k_3\in\mathbb{F}_3\)
	such that
	\[
	\begin{cases}
		k_1x+k_2y+k_3z=\dfrac{a+b}{2},\\[2pt]
		k_1x^t+k_2y^t+k_3z^t=c-k_4w^t.
	\end{cases}
	\]
	Since \(x,y,z\) are squares, we have
	\(x^{s+1}=x\), \(y^{s+1}=y\), and \(z^{s+1}=z\).
	Thus, all three equations in \eqref{eq:four-column-system} hold.
\end{proof}

\begin{lemma}\label{lem: C(1,1+s,t) low bound}
	Suppose that $d<m$, then
	$
	\rho\bigl(C_{(1,1+s,t)}\bigr) > 3.
	$
\end{lemma}

\begin{proof}
	If $t$ is odd. We show that the syndrome
	$(-1,0,1)^{\top}$ cannot be expressed as an $\mathbb{F}_3$-linear
	combination of at most three columns of the parity-check matrix.
	Since the second entry of every column is nonzero, one column
	cannot represent this syndrome.
	
	Suppose that two columns suffice. Then there exist
	$k_1,k_2 \in \mathbb{F}_3^{*}$ and distinct
	$x,y \in \mathbb{F}_{3^m}^{*}$ such that
	\[
	\begin{cases}
		k_1x+k_2y=-1,\\
		k_1x^{s+1}+k_2y^{s+1}=0,\\
		k_1x^t+k_2y^t=1.
	\end{cases}
	\]
	If $x$ and $y$ are both squares or both nonsquares, then the
	left-hand side of the second equation is equal to that of the
	first equation up to sign, which is impossible. Reordering the
	two columns if necessary, we may assume that $x$ is a square
	and $y$ is a nonsquare. The first two equations then give
	$k_1x+k_2y=-1$ and $k_1x-k_2y=0$, hence $k_1x=k_2y=1$. Since $-1$ is a nonsquare in
	$\mathbb{F}_{3^m}^{*}$, it follows that
	$(k_1,x)=(1,1)$, $(k_2,y)=(-1,-1)$. 
	As $t$ is odd, we obtain $k_1x^t+k_2y^t=1+1=-1$, 
	contradicting the third equation.
	
	Now suppose that three columns suffice. Then there exist
	$k_1,k_2,k_3 \in \mathbb{F}_3^{*}$ and pairwise distinct
	$x,y,z \in \mathbb{F}_{3^m}^{*}$ such that
	\[
	\begin{cases}
		k_1x+k_2y+k_3z=-1,\\
		k_1x^{s+1}+k_2y^{s+1}+k_3z^{s+1}=0,\\
		k_1x^t+k_2y^t+k_3z^t=1.
	\end{cases}
	\]
	The first two equations exclude the cases in which $x,y,z$ are
	all squares or all nonsquares. After reordering the columns,
	there are two cases.
	
	\emph{Case (i).} Suppose that $x$ and $y$ are squares and $z$ is
	a nonsquare. The first two equations give $k_3z=1$. Since $z$ is a nonsquare, we have $k_3=z=-1$. Thus $k_3z^t=1$,
	and the third equation gives
	\[
	k_1x^t+k_2y^t=0,
	\qquad
	\left(\frac{x}{y}\right)^t
	=-\frac{k_2}{k_1}\in\{1,-1\}.\]
	Since $x/y$ is a square, $(x/y)^t$ is also a square. As $-1$
	is a nonsquare, it follows that $(x/y)^t=1$. Moreover,
	$(x/y)^s=1$ and $\gcd(s,t)=1$. Thus $x=y$, a contradiction.
	
	\emph{Case (ii).} Suppose that $x$ and $y$ are nonsquares and
	$z$ is a square. Again, the first two equations give $k_3z=1$.
	Since $z$ is a square, we have $k_3=z=1$. Substitution into the
	third equation yields
	\[
	k_1x^t+k_2y^t=0,
	\qquad
	\left(\frac{x}{y}\right)^t
	=-\frac{k_2}{k_1}\in\{1,-1\}.
	\]
	The quotient of two nonsquares is a square. Therefore, the same
	argument as in Case~(i) gives $x=y$, again a contradiction.
	This proves that $(-1,0,1)^{\top}$ cannot be represented by at
	most three columns when $t$ is odd.
	
	When $t$ is even, consider the vector $(0,-1,1)^{\top}$. By the same
	argument as in the odd case, this vector cannot be expressed as an
	$\mathbb{F}_3$-linear combination of at most three columns of the
	parity-check matrix. Therefore,
	\[
	\rho\bigl(C_{(1,1+s,t)}\bigr) \geq 4.
	\]
	\end{proof}
	
\begin{remark}
	When $d=m$, the covering radius of $\rho(C_{(1,1+s,t)})=2$.
	Indeed, in this case $m\mid k$ and $2t\equiv 2\pmod n$, we have $n=2s$, $t\equiv 1$ or $t\equiv s+1\pmod n$.
	Thus the check corresponding to $t$ repeats one of the other two,
	and a parity-check matrix in extension-field notation is
	\[
	H=
	\begin{pmatrix}
		1 & \alpha & \alpha^2 & \cdots & \alpha^{n-1}\\
		1 & \alpha^{s+1} & \alpha^{2(s+1)} & \cdots & \alpha^{(n-1)(s+1)}
	\end{pmatrix}.
	\]
	
	Let $(a,b)^{\top}\in\mathbb{F}_{3^m}^{2}$. Since $m$ is odd,
	exactly one of $u$ and $-u$ is a square for each
	$u\in\mathbb{F}_{3^m}^{*}$. We may therefore choose a nonzero
	square $x$, a nonsquare $y$, and $k_1,k_2\in\mathbb{F}_3$ such that
	\[
	k_1x=\frac{a+b}{2},
	\qquad
	k_2y=\frac{a-b}{2},
	\]
	taking the corresponding coefficient to be zero whenever the
	right-hand side is zero. By Euler's criterion, $x^{s+1}=x$ and
	$y^{s+1}=-y$. Hence
	\[
	k_1\begin{pmatrix}x\\x^{s+1}\end{pmatrix}
	+k_2\begin{pmatrix}y\\y^{s+1}\end{pmatrix}
	=
	\begin{pmatrix}k_1x+k_2y\\k_1x-k_2y\end{pmatrix}
	=
	\begin{pmatrix}a\\b\end{pmatrix}.
	\]
	Thus every syndrome is an $\mathbb{F}_3$-linear combination of
	at most two columns of $H$. The syndrome $(1,0)^{\top}$ requires
	two columns, since every nonzero scalar multiple of a column of
	$H$ has a nonzero second entry. Consequently,
	$\rho\bigl(C_{(1,1+s,t)}\bigr)=2$.
\end{remark}

\appendix[Reproducible finite-field verification]\label{app:computation}
The accompanying C++17 program \texttt{verify\_lemma21.cpp}
verifies \eqref{eq:main-system} for $m=2,4,6$
using exact arithmetic in $\F_{3^m}$. For each $m$, it sets
$q=3^{m/2}$, enumerates all ordered triples
$(x,y,z)\in(\F_{3^m}^{*})^3$, and records the resulting pairs
\[
\bigl(x^2+y^2-z^2,\ x^{q+2}+y^{q+2}-z^{q+2}\bigr).
\]

The program checks that every target $(a,b)$ with $a$ a nonsquare
in $\F_{3^m}^{*}$ and $b\in\F_{3^m}^{*}$ occurs among the
recorded pairs. The coverage counts are
\[
32/32,\qquad 3200/3200,\qquad 264992/264992
\]
for $m=2,4,6$, respectively. Thus every such syndrome
$(a,b)^{\top}$ has the required signed three-column
representation in each of these cases.

\clearpage

\end{document}